\documentclass[aps,preprint,nofootinbib,superscriptaddress]{revtex4}
\usepackage{amsmath,graphicx}
\usepackage[section]{placeins}
\usepackage[hidelinks]{hyperref}

\makeatletter
\renewcommand{\frontmatter@preabstractspace}{39pt}
\makeatother

\newcommand{\GeV}{\mathrm{GeV}}

\begin{document}

\title{Inclusive $\eta_c$ photoproduction as~a~probe~of~color-octet~matrix~elements}

\author{Qi-Ming Feng}
\affiliation{School of Physics, University of Chinese Academy of Sciences, Beijing 100049, China}
\author{Cong-Feng Qiao\footnote{qiaocf@ucas.ac.cn}}
\affiliation{School of Physics, University of Chinese Academy of Sciences, Beijing 100049, China}
\affiliation{International Centre for Theoretical Physics Asia-Pacific, Beijing 100190, China\\}

\begin{abstract}
Inclusive $\eta_c$ photoproduction in $ep$ collisions provides an independent test of color-octet matrix elements. We investigate this process at HERA, the EIC, and the EicC in nonrelativistic QCD, retaining terms through order $\alpha\alpha_s^3$ in photoproduction. The next-to-leading-order (NLO) QCD corrections substantially enhance resolved production, which dominates at small inelasticity $z$. In this region the color-singlet channel accounts for most of the rate at HERA and the EIC. We notice that the direct color-octet mechanism dominates the yields of $\eta_c$ production at large $z$, in which the NLO correction reverses the sign of $P$-wave short-distance coefficient. Fits to $J/\psi$ data predict markedly different large-$z$ rates and, at the EicC, even opposite trends in $d\sigma/dz$.
\end{abstract}
\maketitle
\clearpage
\raggedbottom

\section{Introduction}
\label{sec:intro}

Heavy-quarkonium production provides a testing ground for QCD factorization. In nonrelativistic QCD (NRQCD) factorization~\cite{BBL}, the inclusive production cross section is organized as a double expansion in the strong coupling $\alpha_s$ and the relative velocity $v$ of the heavy $Q\bar Q$ pair. The short-distance coefficient for each intermediate state multiplies a universal long-distance matrix element (LDME)~\cite{Petrelli,BrambillaReview,QuarkoniumReview}. Over the past decades, NRQCD has been widely used to study quarkonium production in $e^+e^-$, hadron--hadron, and photon--proton collisions~\cite{BraatenFleming1995,CK1996,ZhangGaoChao2006,Campbell2007,GongWang2009,BK2010,MaWangChao2011,Bodwin2014,Feng2019CS,FengQiao2024,FengQiao2025}. For $S$-wave quarkonia the color-singlet (CS) state is leading in $v$, but the velocity-suppressed color-octet (CO) states can have large short-distance coefficients. The LDME-weighted CO contributions can have opposite signs and partially cancel. For example, different combinations of CO matrix elements describe similar $J/\psi$ yields but give different polarization predictions~\cite{BK2011,Chao2012,Feng2019,BCVW2023,BBW2025}. Independent constraints on these matrix elements are therefore important.

The $\eta_c$ is particularly useful in this respect because heavy-quark spin symmetry relates its CO matrix elements to those of the $J/\psi$. Several sets inferred from $J/\psi$ data overestimated the prompt $\eta_c$ yields measured by LHCb at 7 and 8 TeV~\cite{LHCb2015,BHK2015}, while the CS contribution alone could account for much of the measured transverse-momentum spectrum~\cite{Han2015,Zhang2015,Feng2019CS}. At 13 TeV the prompt $\eta_c/J/\psi$ cross-section ratio showed a hint of a rise with transverse momentum $p_T$~\cite{LHCb2020,LHCb2024}. At high energies, the $p_T$-integrated CS hadroproduction cross section can turn negative at next-to-leading order (NLO) for some choices of the factorization scale~\cite{LansbergOzcelik2021}.

Photoproduction offers a complementary probe because the short-distance coefficients differ from those in hadroproduction. At finite $p_T$, charge conjugation forbids the direct CS subprocess $\gamma g\to c\bar c[{}^1S_0^{[1]}]+g$, while the three leading CO channels contribute at order $\alpha\alpha_s^2$~\cite{Hao1999,Meijer2008}. The direct CS contribution first appears one order higher in $\alpha_s$~\cite{Zhang2019,Serri2026}. Resolved contributions are suppressed at the large photon virtualities of deep-inelastic $\eta_c$ production~\cite{ZhangMo2021}. A quasireal photon, however, can supply a gluon to produce a CS pair already at Born level. The importance of direct and resolved photons varies with $p_T$ and inelasticity $z$, as in $J/\psi$ photoproduction at HERA~\cite{H1,CK1996,ButenschoenThesis,BK2010,FLM2006}. The HERA study of $\eta_c$ production in Ref.~\cite{Zhang2019} combined Born CO coefficients with LDMEs from NLO fits. The resolved CS channel dominated the integrated rate within the chosen cuts, while CO production dominated at high $p_T$ for most fits.

At large $z$, the phase space for resolved photoproduction narrows and the direct CO channels become more prominent. The shape of the spectrum then depends on how the $S$- and $P$-wave contributions combine. It is therefore important to establish how NLO corrections affect the sensitivity of the $\eta_c$ spectrum to the CO matrix elements extracted from $J/\psi$ data. We investigate inclusive $\eta_c$ photoproduction at HERA, the Electron--Ion Collider (EIC), and the Electron--Ion Collider in China (EicC)~\cite{EICQuarkonium2025,EIC,EicC}. The calculation combines direct CO and resolved CS and CO production through NLO with the leading direct CS channels in a common photon factorization scheme. We compare the distributions in $p_T$, $z$, and the $\gamma p$ invariant mass $W$ for six LDME sets. Section~\ref{sec:formalism} describes the calculation, and Sec.~\ref{sec:numerical} presents the spectra and their decomposition by production channel. We summarize the results in Sec.~\ref{sec:conclusions}.

\section{Formalism}
\label{sec:formalism}

In NRQCD factorization~\cite{BBL}, the cross section for inclusive production of an $\eta_c$ from the hard-scattering $c\bar c$ pair is
\begin{align}
  d\sigma(ep\to e\eta_c+X) &= \sum_n dC_n\,\langle\mathcal{O}^{\eta_c}(n)\rangle,\nonumber\\
  dC_n &= \int dy\, f_{\gamma/e}(y) \sum_{a,b}\int dx_\gamma\,dx_p\,
    f_{a/\gamma}(x_\gamma,\mu_\gamma)\, f_{b/p}(x_p,\mu_p)\,d\hat C_{ab,n}.
  \label{eq:factor}
\end{align}
Here, $d\hat C_{ab,n}$ is the partonic coefficient for producing $c\bar c[n]$. The equivalent photon flux $f_{\gamma/e}(y)$ can be well described by the Weizs\"acker--Williams approximation~\cite{EPA}. The proton parton distribution function is denoted by $f_{b/p}(x_p,\mu_p)$. For a direct photon, $a=\gamma$ and $f_{\gamma/\gamma}(x_\gamma)=\delta(1-x_\gamma)$. For a resolved photon, $f_{a/\gamma}(x_\gamma,\mu_\gamma)$ is the density of parton $a=q,\bar q,g$ with photon momentum fraction $x_\gamma$. The sum over $n$ includes the CS state ${}^1S_0^{[1]}$ and the CO states ${}^1S_0^{[8]}$, ${}^3S_1^{[8]}$, and ${}^1P_1^{[8]}$, at leading order in the relative velocity for each state.

At finite $p_T$, direct CO production starts at order $\alpha\alpha_s^2$ in the $\gamma p$ cross section. All three CO states contribute in photon--gluon fusion, \mbox{$\gamma g\to c\bar c[n]+g$}. The two CO $S$-wave states also contribute in \mbox{$\gamma q\to c\bar c[n]+q$}. Here, $q=u,d,s$, with charge conjugates understood.

\begin{samepage}
At order $\alpha\alpha_s^3$, the one-loop corrections to these Born amplitudes are accompanied by the real-emission processes
\begin{equation}
\begin{gathered}
  \gamma g\to c\bar c[n]+gg,\qquad
  \gamma g\to c\bar c[n]+q\bar q,\\
  \gamma g\to c\bar c[n]+c\bar c,\qquad
  \gamma q\to c\bar c[n]+qg.
\end{gathered}
\label{eq:real}
\end{equation}
\end{samepage}
The same tree amplitudes projected onto $n={}^1S_0^{[1]}$ give the leading direct CS contribution.

For resolved photons, the Born subprocesses are
\begin{equation}
\begin{gathered}
  gg\to c\bar c[n]+g,\qquad
  gq\to c\bar c[n]+q,\\
  qg\to c\bar c[n]+q,\qquad
  q\bar q\to c\bar c[n]+g,
\end{gathered}
\label{eq:resolved}
\end{equation}
including charge-conjugate channels and the CS and CO projections. The partonic cross sections begin at order $\alpha_s^3$. Counting the pointlike photon densities as $\mathcal O(\alpha/\alpha_s)$ places the resolved Born and NLO terms at the same orders in the $\gamma p$ cross section as direct CO production.

For the virtual corrections, we generate the one-loop diagrams with \textsc{FeynArts}~\cite{FeynArts}. The loop integrals for direct CO production and for the resolved ${}^1S_0^{[1]}$ and ${}^1P_1^{[8]}$ channels are reduced with \textsc{Kira}~\cite{Kira}. For both resolved CO $S$-wave channels, our analytic results for the finite virtual contributions agree with those obtained from \textsc{FDCHQHP}~\cite{FDCHQHP}. We calculate the additional closed charm-quark loops separately. Ultraviolet and infrared divergences are regulated in $d=4-2\epsilon$ dimensions. We renormalize the charm mass and field on shell and $\alpha_s$ in the three-flavor $\overline{\mathrm{MS}}$ scheme. The Coulomb singularity of the heavy pair cancels in matching to the perturbative NRQCD matrix elements. The soft and final-state collinear poles cancel against those from integrated real emission.

For real emissions, we use the two-cutoff phase-space slicing method~\cite{HarrisOwens,BK2020}. For direct production, cutoff independence was checked with soft cutoffs $\delta_s=10^{-3},10^{-4},10^{-5}$ and collinear cutoffs $\delta_c=10^{-2}\delta_s$. The resolved checks used $\delta_s=10^{-4},10^{-5},10^{-6}$ with $\delta_c=10^{-6}\delta_s$ and covered eight representative kinematic points. The remaining initial-state collinear poles are absorbed into the parton densities in the $\overline{\mathrm{MS}}$ scheme. In direct photoproduction, the photon quark densities absorb the collinear $\gamma\to q\bar q$ pole. We therefore convert the GRV higher-order photon densities from $\mathrm{DIS}_\gamma$ to $\overline{\mathrm{MS}}$~\cite{GRV,GRVscheme}. We also include the infrared-finite contribution from open-charm final states at the same perturbative order.

In the ${}^1P_1^{[8]}$ channel, differentiation of the heavy-pair soft current gives an additional pole. Its residue involves the ${}^1S_0^{[8]}$ Born coefficient in direct production and both the CS and CO ${}^1S_0$ Born coefficients in resolved production. Renormalization of the corresponding $S$-wave operators cancels the pole and leaves a dependence on the NRQCD factorization scale $\mu_\Lambda$ in the finite $P$-wave coefficient~\cite{BK2020,FKSQuarkonium}.

In the numerical calculation, VEGAS is used to evaluate the multidimensional phase-space integrals~\cite{Lepage1978,Cuba}. The $\gamma g\to\eta_c+gg$ contribution to the integrated $ep$ cross section agrees with Ref.~\cite{Serri2026} for its EIC setup.

\section{Numerical results}
\label{sec:numerical}

We consider inclusive $\eta_c$ photoproduction at HERA, the EIC, and the EicC in the inelastic region $p_T>1~\GeV$ and $0.3<z<0.9$~\cite{H1}, with the upper $z$ cut suppressing diffractive production. The beam configurations are $27.5~\GeV$ electrons on $920~\GeV$ protons at HERA, $18~\GeV$ electrons on $275~\GeV$ protons at the EIC, and $3.5~\GeV$ electrons on $20~\GeV$ protons at the EicC~\cite{EIC,EicC}. The corresponding photon--proton energy ranges are $60<W<240~\GeV$, $20<W<80~\GeV$, and $5<W<15~\GeV$, respectively. To select quasireal photons, the photon virtuality is restricted to $Q^2<2.5~\GeV^2$ at HERA and $Q^2<1~\GeV^2$ at the EIC and the EicC.

The proton parton densities and the two-loop coupling $\alpha_s$ are taken from the three-flavor CT14nlo\_NF3 set~\cite{CT14}. We take $m_c=1.5~\GeV$ and $\alpha=1/137$, with renormalization and collinear factorization scales $\mu_R=\mu_p=\mu_\gamma=\sqrt{4m_c^2+p_T^2}$ and NRQCD factorization scale $\mu_\Lambda=m_c$. The CS matrix element is taken to be $\langle\mathcal{O}^{\eta_c}({}^1S_0^{[1]})\rangle=0.387~\GeV^3$~\cite{Zhang2019}. At leading order in the relative heavy-quark velocity, heavy-quark spin symmetry relates the CO matrix elements to those for $J/\psi$~\cite{BHK2015},
\begin{equation}
  \begin{aligned}
    \langle\mathcal{O}^{\eta_c}({}^1S_0^{[8]})\rangle &= \frac{1}{3}\langle\mathcal{O}^{J/\psi}({}^3S_1^{[8]})\rangle,\\
    \langle\mathcal{O}^{\eta_c}({}^3S_1^{[8]})\rangle &= \langle\mathcal{O}^{J/\psi}({}^1S_0^{[8]})\rangle,\\
    \langle\mathcal{O}^{\eta_c}({}^1P_1^{[8]})\rangle &= 3\langle\mathcal{O}^{J/\psi}({}^3P_0^{[8]})\rangle.
  \end{aligned}
  \label{eq:hqss}
\end{equation}
Table~\ref{tab:ldme} lists the six sets of CO matrix elements used in the calculation.

\begin{table}
  \caption{Color-octet LDMEs for $\eta_c$ production, in units of $10^{-3}~\GeV^3$. BK, BCVW, and BBW denote Butensch\"on--Kniehl, Brambilla--Chung--Vairo--Wang, and Brambilla--Butensch\"on--Wang, respectively.}
  \label{tab:ldme}
  \begin{ruledtabular}
    \begin{tabular}{lrrr}
      Set & ${}^1S_0^{[8]}$ & ${}^3S_1^{[8]}$ & ${}^1P_1^{[8]}/m_c^2$\\
      \hline
      BK~\cite{BK2011} & 0.560 & 30.400 & $-12.107$\\
      Chao \textit{et al.}~\cite{Chao2012} & 1.000 & 89.000 & 16.800\\
      Sun--Zhang~\cite{SunZhang2018,Zhang2019} & 3.600 & 7.400 & 60.000\\
      Feng \textit{et al.}~\cite{Feng2019} & 0.590 & 56.600 & 10.260\\
      BCVW~\cite{BCVW2023} & 5.533 & $-34.700$ & 92.100\\
      BBW~\cite{BBW2025} & 3.500 & 0.680 & 56.370\\
    \end{tabular}
  \end{ruledtabular}
\end{table}

\begin{samepage}
We present differential cross sections in transverse momentum $p_T$, inelasticity $z$, and photon--proton energy $W$. The transverse momentum is defined relative to the $\gamma p$ axis. For $e(\ell)p(p)\to e(\ell')\eta_c(P)+X$, with photon momentum $k=\ell-\ell'$,
\[
  z=\frac{p\cdot P}{p\cdot k},\qquad
  W^2=(p+k)^2\simeq y s_{ep},\qquad
  y=\frac{p\cdot k}{p\cdot\ell}.
\]
In the proton rest frame $z=E_{\eta_c}/E_\gamma$. With $s_{ep}=(p+\ell)^2$, the relation $W^2\simeq y s_{ep}$ neglects the beam masses and photon virtuality $Q^2=-k^2$. Error bars show numerical integration uncertainties, summed linearly with the absolute LDME weights for the cross sections.
\end{samepage}

\subsection{Color-singlet and color-octet contributions}

\begin{figure}[!ht]
  \centering
  \includegraphics[width=\linewidth]{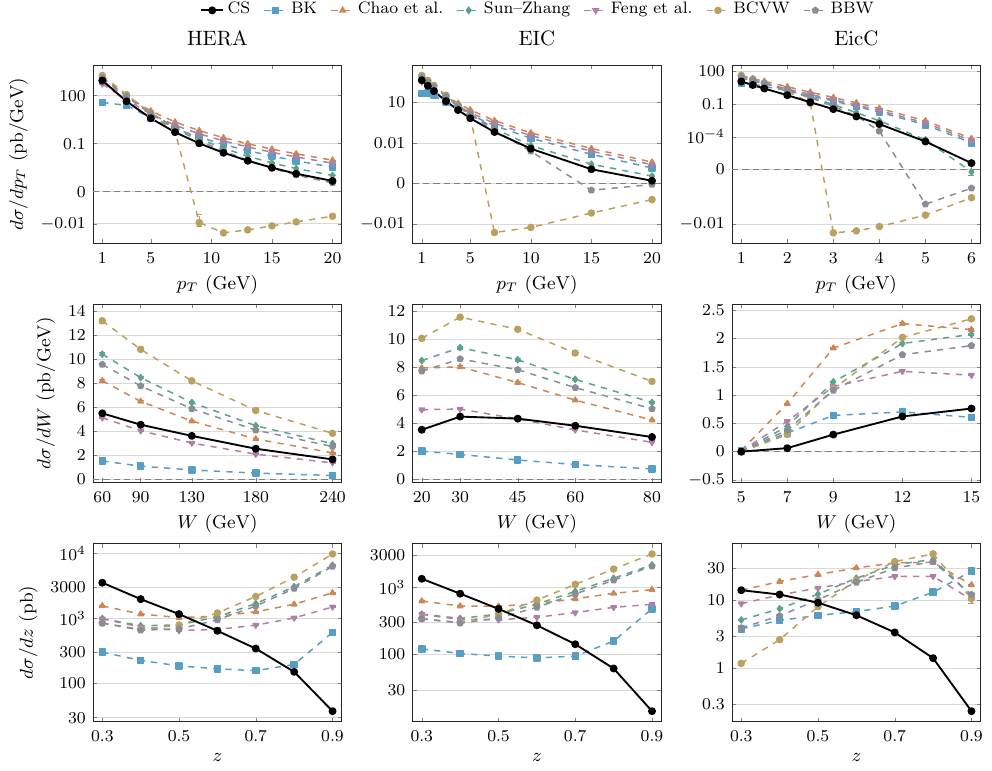}
  \caption{CS and CO contributions to the $p_T$, $W$, and $z$ spectra in $ep\to e\eta_c X$. Both include direct and resolved photons. The solid black curve is the common CS contribution. Dashed curves show the CO contributions for the six LDME sets. The $p_T$ and $z$ panels use a signed logarithmic vertical scale where the plotted range extends below zero.}
  \label{fig:color}
\end{figure}

In Fig.~\ref{fig:color}, the CS channel accounts for most of the small-$z$ cross section at HERA and the EIC. At the EicC the CO contribution can already be comparable to the CS contribution, depending on the LDME set. At $z=0.8$ the combined CO contribution exceeds the CS contribution for all six fits at each collider. CO production also dominates over an intermediate range of $p_T$, which moves to lower transverse momenta at the EicC. The direct CS channel $\gamma g\to\eta_c+c\bar c$ requires a recoil mass of at least $2m_c$, leaving less phase space at the lower $W$ of the EicC. At $p_T=3~\GeV$, this channel accounts for about $5\%$ of the CS spectrum at HERA and $0.5\%$ at the EicC.

\begin{figure}
  \centering
  \includegraphics[width=\linewidth]{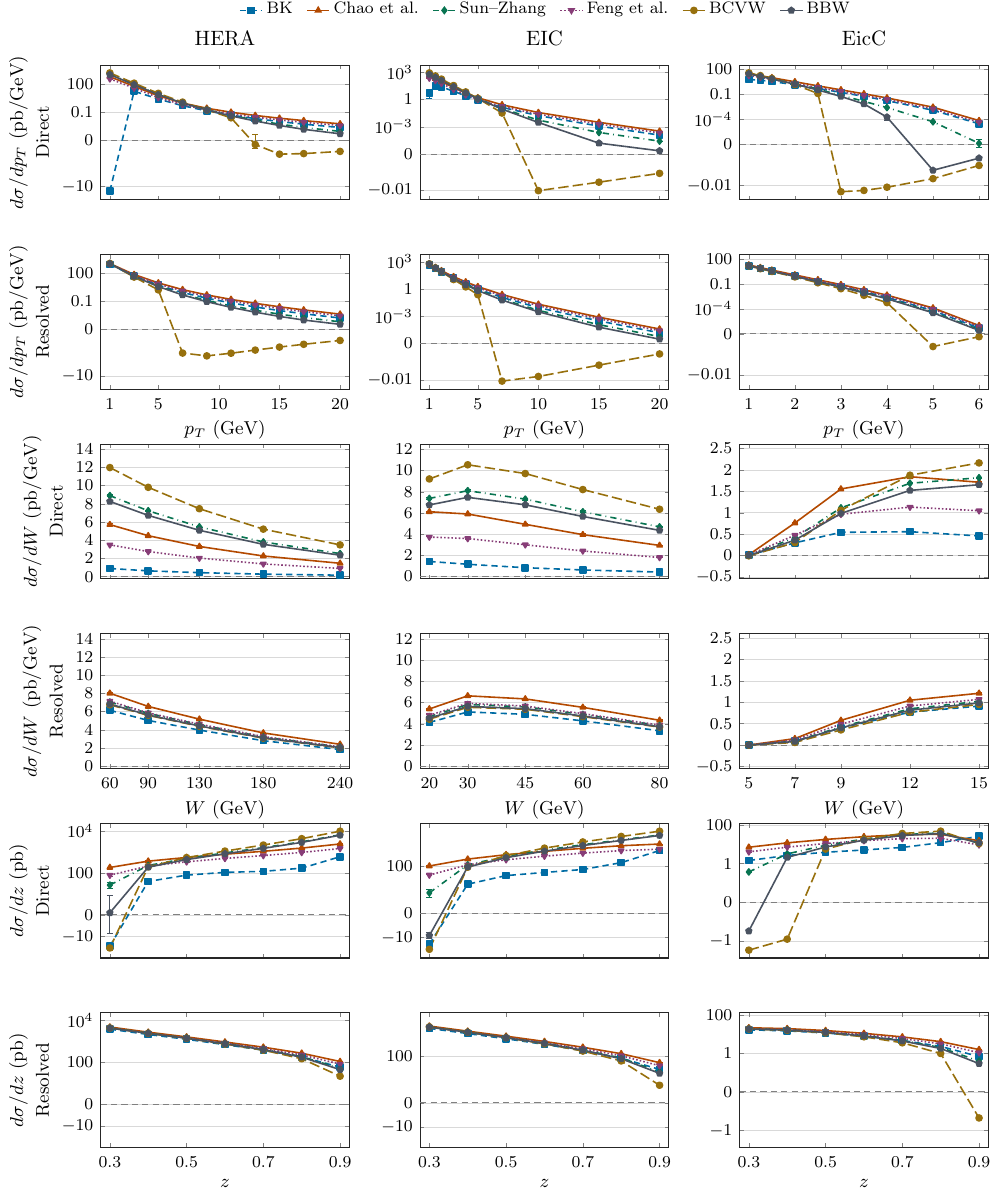}
  \caption{Direct and resolved contributions to $\eta_c$ photoproduction. Each $p_T$, $W$, and $z$ distribution includes both CS and CO production. For each collider and observable, the direct and resolved panels use the same vertical scale.}
  \label{fig:photon}
\end{figure}

\FloatBarrier
\begin{samepage}
\subsection{Direct and resolved photoproduction}

In Fig.~\ref{fig:photon}, resolved photons dominate at small $z$ at all three colliders. At finite $p_T$, the recoiling partons carry some of the photon momentum, so resolved production requires $z<x_\gamma\leq 1$. This interval narrows as $z$ increases, and direct production dominates near the upper cut. For BK at HERA, CO production exceeds CS at $z=0.8$, while resolved photons still contribute about half of the rate.
\end{samepage}

\begin{samepage}
\setlength{\abovedisplayshortskip}{14pt}
\setlength{\belowdisplayshortskip}{14pt}
The $W$ spectrum combines the photon flux with $\sigma_{\gamma p}(W)$, integrated over the same $p_T$ and $z$ cuts,
\begin{equation}
  \frac{d\sigma_{ep}}{dW} = \frac{2W}{s_{ep}}\,
    f_{\gamma/e}\!\left(\frac{W^2}{s_{ep}}\right)\sigma_{\gamma p}(W).
  \label{eq:wflux}
\end{equation}
\end{samepage}
The flux factor falls with $W$. At the EicC the rapid growth of the available phase space yields a rising $ep$ spectrum, whereas at HERA the slower growth of $\sigma_{\gamma p}$ leaves a falling spectrum. At the EIC the competition produces a maximum within the acceptance. Removing the flux factor at $W=60~\GeV$, common to HERA and the EIC, gives consistent $\gamma p$ cross sections.

\subsection{Channel dependence of the QCD corrections}

\begin{figure}
  \centering
  \includegraphics[width=0.90\linewidth]{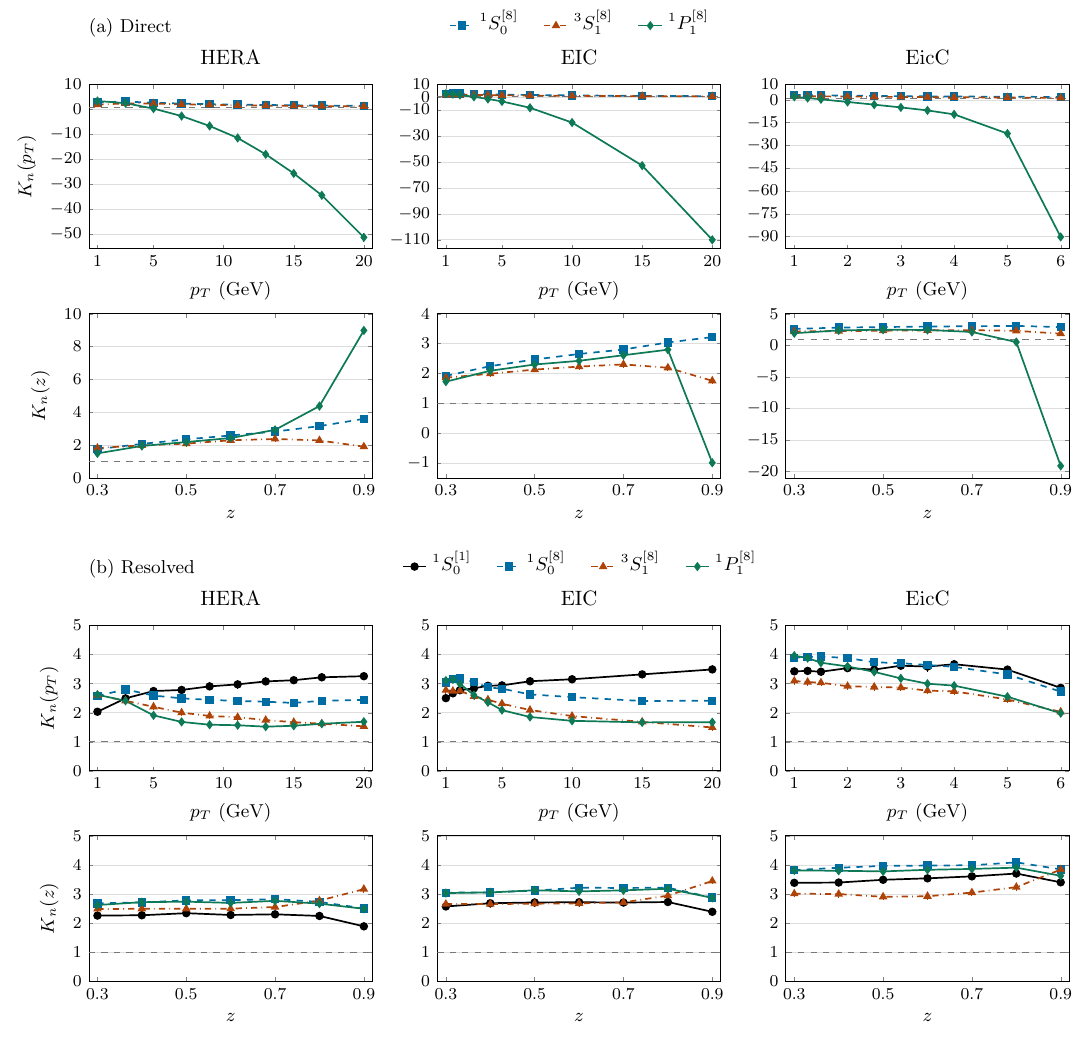}
  \vspace{-0.6\baselineskip}
  \caption{Ratios $K_n(X)=(dC_n^{\rm NLO}/dX)/(dC_n^{\rm Born}/dX)$ of the differential $ep$ coefficients in Eq.~\eqref{eq:factor}.}
  \label{fig:order}
\end{figure}

For the direct CO channels in Fig.~\ref{fig:order}(a), NLO corrections enhance both $S$-wave coefficients over most of the $p_T$ range, whereas the $P$-wave coefficient, positive at Born level, turns negative in the tail. The sign change occurs at lower $p_T$ as the collider energy decreases. The large negative ratio in the tail reflects the faster falloff of the Born coefficient. In the large-$z$ region the direct ${}^1S_0^{[8]}$ coefficient is enhanced at all three colliders. At $z=0.9$ the direct ${}^1P_1^{[8]}$ coefficient remains positive at HERA and is negative at both the EIC and the EicC. For the Sun--Zhang, BCVW, and BBW fits at the EicC, the negative NLO correction to the LDME-weighted $P$-wave contribution outweighs the combined enhancement of the two $S$-wave contributions and reduces the direct CO rate.

In Fig.~\ref{fig:order}(b), NLO corrections enhance all four resolved coefficients at every $p_T$ and $z$ shown. After weighting the channels by their LDMEs, the resolved rate at $z=0.3$ exceeds twice its Born value for every fit and collider. At the EIC, replacing only the direct CO coefficients by their Born values at this point reduces the total by less than $4\%$.

\FloatBarrier
\subsection{Sensitivity to the color-octet matrix elements}

\begin{figure}[!ht]
  \centering
  \includegraphics[width=\linewidth]{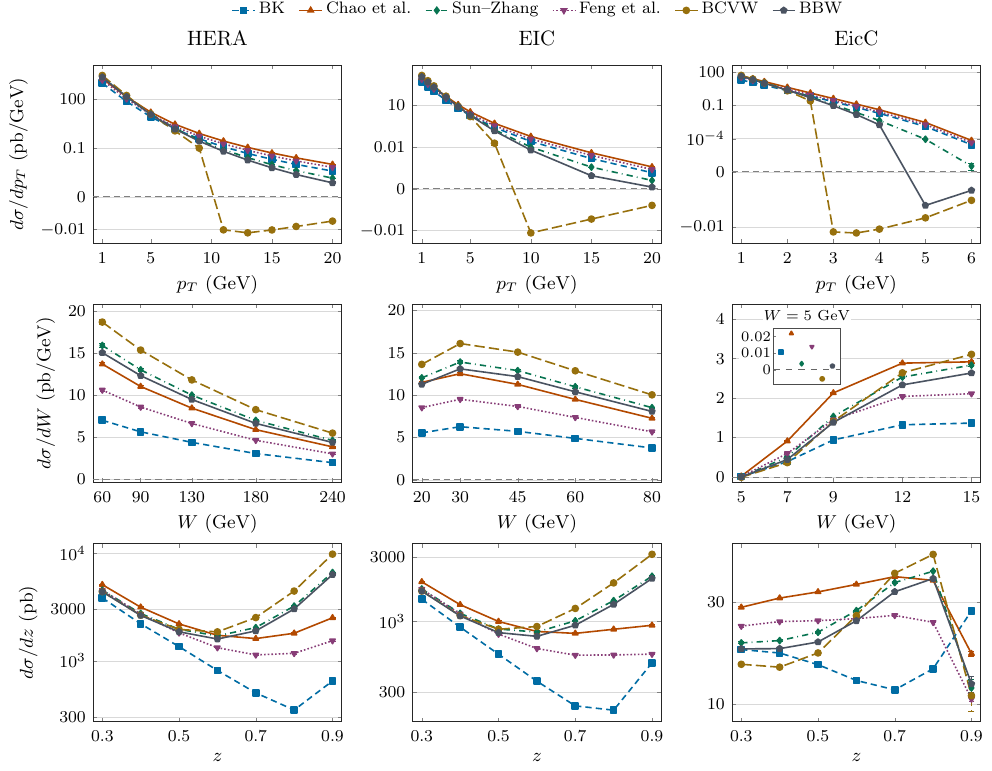}
  \caption{$p_T$, $W$, and $z$ spectra for the LDME sets in Table~\ref{tab:ldme}.}
  \label{fig:ldme}
\end{figure}

The common resolved CS contribution limits the spread among the low-$z$ spectra in Fig.~\ref{fig:ldme} at HERA and the EIC. At large $z$ the spread reflects how the three LDME-weighted CO contributions combine. Among the sampled EIC points, the largest ratio between central predictions occurs at $z=0.8$. For BK the negative $P$-wave term partly cancels the two CO $S$-wave contributions, giving the lowest rate. For BCVW the two spin-singlet CO terms add and outweigh the negative ${}^3S_1^{[8]}$ term, giving the highest rate. At $z=0.9$ the direct CO fraction is larger for both fits. The direct $P$-wave coefficient has changed sign, and its contribution is positive for BK and negative for BCVW. Both spectra rise, but the larger fractional increase for BK reduces the BCVW-to-BK ratio from 8.7 to 6.4.

At the EicC only BK predicts a rise from $z=0.8$ to $0.9$. With its negative $P$-wave LDME, the direct ${}^1P_1^{[8]}$ term accounts for nearly the entire increase as its coefficient changes sign. For BCVW the $P$-wave LDME is positive, and the decrease in this channel outweighs the combined increase from the others.

In the high-$p_T$ tail, the BCVW fit at the central scales gives negative ${}^3S_1^{[8]}$ and ${}^1P_1^{[8]}$ terms that outweigh the positive CS and ${}^1S_0^{[8]}$ terms at all three colliders, driving the fixed-order cross section below zero. At the EicC the BBW spectrum also turns negative in the tail, where its negative $P$-wave contribution alone outweighs the other channels. BCVW gives a negative $d\sigma/dW$ at the lower EicC $W$ cut as well.

\section{Summary and conclusions}
\label{sec:conclusions}

We have studied inclusive $\eta_c$ photoproduction at HERA, the EIC, and the EicC within NRQCD, including direct and resolved contributions through $\mathcal{O}(\alpha\alpha_s^3)$. We find that measurements of $d\sigma/dz$ in adjacent large-$z$ bins at $ep$ colliders provide a sensitive test of the color-octet mechanism. Predictions based on CO matrix elements extracted from $J/\psi$ data differ markedly in their large-$z$ rates at HERA and the EIC. At the EicC, they even disagree on whether the spectrum rises or falls toward the upper $z$ cut.

NLO corrections enhance resolved production at small $z$, where its sizable CS contribution limits sensitivity to the CO matrix elements at HERA and the EIC. As $z$ increases, the phase space for resolved production narrows, and the direct CO channels dominate near the upper cut. At the EicC, the direct ${}^1P_1^{[8]}$ coefficient changes sign with $z$ at NLO, altering the cancellations among the CO channels. A measured rise in this region would therefore challenge LDME inputs that describe $J/\psi$ yields but predict a falling $\eta_c$ spectrum.

\vspace{0.5cm} 
\textit{Acknowledgments}---This work was supported in part by the National Key Research and Development Program of China under Contracts No.~2025YFA1613900, and by the National Natural Science Foundation of China(NSFC) under the Grants 12475087 and 12235008. 

\FloatBarrier

\end{document}